\documentclass[aps,prb,10pt,superscriptaddress,amsmath,amssymb,twocolumn,amsfonts,floatfix,longbibliography]{revtex4-2}
\usepackage{mathtools}
\usepackage{braket}
\usepackage[dvipsnames]{xcolor}

\usepackage{subfigure}
\usepackage{upgreek}
\usepackage{pgffor}
\usepackage{silence}
\usepackage[colorlinks=true,linktoc=page,linkcolor=blue,citecolor=magenta,urlcolor=Fuchsia]{hyperref}
\usepackage[normalem]{ulem}
\usepackage{sidecap,tikz}
\usepackage{orcidlink}
\usepackage{makecell}
\usepackage{mathrsfs}
\usepackage{comment}
\usepackage{amssymb}
\usepackage{multirow}
\usepackage{makecell}
\usepackage{booktabs}
\usepackage{hhline}

\newcommand{\beq}{\begin{equation}}
\newcommand{\eeq}{\end{equation}}
\newcommand{\bea}{\begin{eqnarray}}
\newcommand{\eea}{\end{eqnarray}}

\mathchardef\mhyphen="2D

\begin{document}

\title{Symmetry-dependent nonlinear optical response of altermagnetic superconductors}

\author{Debamalya Dutta\,\orcidlink{0000-0003-4562-9745}}\email{debamalya.ac@gmail.com}
\affiliation{Department of Physics, Indian Institute of Technology Gandhinagar, Gujarat 382355, India}

\author{{Sudeep Kumar Ghosh}\,\orcidlink{0000-0002-3646-0629}}
\thanks{Jointly supervised this work}
\email{skghosh@iitk.ac.in}
\affiliation{Department of Physics, Indian Institute of Technology Kanpur, Uttar Pradesh 208016, India}

\author{{Abhisek Samanta}
\orcidlink{0009-0002-5935-8093}}
\thanks{Jointly supervised this work}
\email{abhisek.samanta@iitgn.ac.in}
\affiliation{Department of Physics, Indian Institute of Technology Gandhinagar, Gujarat 382355, India}

\date{\today}

\begin{abstract}
Altermagnetism combines momentum-dependent spin splitting with zero net magnetization, providing a unique setting for superconductivity. However, its influence on condensate dynamics and nonlinear optical responses remains poorly understood. We investigate spin-singlet $s$-wave superconductivity in a square-lattice altermagnetic metal with exchange fields of $d_{x^2-y^2}$ and $d_{xy}$ symmetry. Combining self-consistent equilibrium calculations with real-time simulations, we find distinct superconducting phase diagrams and nonlinear terahertz (THz) responses. In the normal state, the separable nearest-neighbor dispersion of the $d_{x^2-y^2}$ model makes the current along a principal lattice axis insensitive to the perpendicular pump component, unlike in the $d_{xy}$ model.
In the superconducting state, both models exhibit enhanced third-harmonic generation (THG) when the pump frequency $\omega_{\mathrm p}$ satisfies $2\omega_{\mathrm p}\simeq 2\Delta_0$, where $\Delta_0$ is the equilibrium superconducting gap. 
At finite temperature, increasing the exchange field suppresses $\Delta_0$ in the $d_{x^2-y^2}$ model but hardly in the $d_{xy}$ model. For axial polarization, THG follows the same trend.
% At finite temperature, increasing the exchange field suppresses $\Delta_0$ and for axial polarization, the THG response in the $d_{x^2-y^2}$ model, while the $d_{xy}$ model is largely unaffected. 
This contrast originates from the van Hove points, which dominate pairing at half-filling and where the $d_{x^2-y^2}$ exchange field is maximal in magnitude whereas the $d_{xy}$ field vanishes. A third-order analytical calculation reveals that charge-density fluctuations (CDF) dominate over the Higgs mode in the resonant THG response of both models.
At finite temperature, a stronger exchange field enhances the Higgs contribution and suppresses the CDF contribution in the $d_{x^2-y^2}$ model, while both remain nearly unchanged in the $d_{xy}$ model. Our results link altermagnetic symmetry to nonlinear superconducting dynamics, suggesting THz spectroscopy as a probe of altermagnetic order symmetry.
\end{abstract}

\maketitle

\section{Introduction}
Intense terahertz (THz) fields provide a powerful means of driving superconductors far from equilibrium and probing collective condensate dynamics that are otherwise difficult to access through equilibrium measurements~\cite{annurev_conmatphys_031119_050813,PhysRevB.101.184519,PhysRevB.111.144512,PhysRevB.103.014512,PhysRevB.104.174508,PhysRevLett.120.117001,PhysRevLett.109.187002,PhysRevLett.124.207003}. In parallel, altermagnetism has emerged as a distinct form of magnetic order characterized by
momentum-dependent spin splitting despite zero net magnetization~\cite{PhysRevX.12.031042,PhysRevX.12.040501,JUNGWIRTH2025100162}. The resulting spin-dependent electronic structure modifies the Fermi surface, quasiparticle spectrum, and available phase space for Cooper pairing, providing a new setting for exploring the interplay between magnetism and superconductivity~\cite{2025arXiv251009170L,Jasiewicz2026,PhysRevB.111.054501,PhysRevB.110.L220503,zylh-rqxl,wzch-zzwg}.

The nonlinear optical response of conventional and unconventional superconductors has been extensively studied, with THz third-harmonic generation (THG) providing access to collective amplitude fluctuations and other nonlinear contributions to the optical current. More recently, the interplay between altermagnetism and superconductivity has attracted considerable attention, with theoretical studies predicting finite-momentum pairing, singlet--triplet mixing, unconventional gap structures, and topological superconducting phases~\cite{PhysRevB.108.184505,PhysRevB.110.L060508,2025arXiv250710700P,Zhang2024,2026arXiv260112905H,4318-ttvf,Fukaya_2025}. The optical response of altermagnets has also begun to be explored, including recent studies of third-order optical processes in normal-state $d$-wave altermagnets~\cite{PhysRevB.114.105128, Sarkar2025}. However, how altermagnetic order modifies the collective dynamics of a superconducting condensate and its nonlinear optical response remains largely unexplored. In particular, it is not yet clear how the symmetry of the altermagnetic exchange field influences the coupling between the condensate and an intense THz drive.

\begin{figure}[!t]
    \centering
    \includegraphics[width=\linewidth]{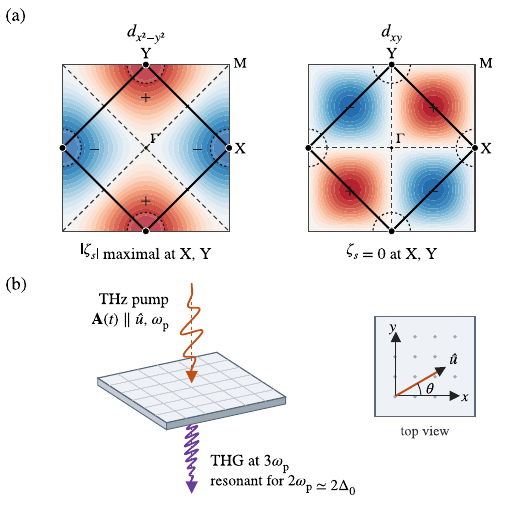}
    \caption{\textbf{Schematic of THz spectroscopy in altermagnetic superconductors:} (a)~Altermagnetic exchange field $\zeta_{s,\mathbf{k}}$ of the $d_{x^2-y^2}$ (left) and $d_{xy}$ (right) models in the Brillouin zone (BZ) of the square lattice. Red ($+$) and blue ($-$) regions show where $\zeta_{s,\mathbf{k}}$ is
positive and negative, respectively. The dashed lines are the nodes,
where $\zeta_{s,\mathbf{k}}=0$. The black diamond is the Fermi surface
of the spin-independent band at half-filling. At the van Hove points X and Y (dots), the density of states and, in the absence of the exchange field, the pairing weight are largest (dotted circles). There, $|\zeta_s|$ is maximal for $d_{x^2-y^2}$ and vanishes for $d_{xy}$. (b)~A THz pump with vector potential $\mathbf{A}(t)\parallel\hat{\mathbf u}$ and frequency $\omega_{\mathrm{p}}$ is incident normally on the superconducting film. The top view shows the angle $\theta$ between $\hat{\mathbf u}$ and the crystal axis $x$. The driven current radiates the third harmonic $3\omega_{\mathrm{p}}$ (THG), which is resonantly enhanced for $2\omega_{\mathrm{p}}\simeq2\Delta_0$.}
    \label{fig:schematic}
\end{figure}

An important question is therefore whether the momentum-space symmetry of altermagnetic spin splitting can produce qualitatively distinct superconducting collective dynamics and nonlinear optical responses. Addressing this question requires isolating the effects of altermagnetic symmetry from those arising from the superconducting pairing structure itself. Although unconventional pairing channels are of considerable interest in altermagnetic systems, they introduce additional momentum-space anisotropies that can complicate this distinction. We therefore consider conventional spin-singlet $s$-wave pairing as a minimal reference, allowing us to identify the effects arising solely from the symmetry of the altermagnetic exchange field. This choice requires care, because the sublattice structure of an altermagnet restricts the allowed pairing states. In the two-band low-energy model of an altermagnet with a large spin-exchange splitting, each spin band resides on one magnetic sublattice, and this spin--sublattice locking forbids on-site spin-singlet pairing~\cite{zylh-rqxl}. If the exchange splitting is much weaker, all four bands of the underlying sublattice model can be present at low energies, and these constraints may change~\cite{zylh-rqxl}. We use instead an effective single-band model, as in earlier studies of proximity-induced $s$-wave pairing in altermagnets~\cite{Zhang2024,PhysRevB.110.165141}, in which the altermagnetic order enters only through the momentum-dependent spin splitting and the sublattice structure is not resolved. On a square lattice, the two independent $d$-wave irreducible representations, $B_{1g}$ and $B_{2g}$, corresponding to $d_{x^2-y^2}$ and $d_{xy}$ symmetries, respectively, provide a minimal and symmetry-complete set for this comparison~\cite{wb4y-tzln,PhysRevB.110.144412}. Importantly, their distinct nodal structures have different relationships to the van Hove points, which dominate the pairing response near half-filling [Fig.~\ref{fig:schematic}(a)].

In this work, we investigate spin-singlet $s$-wave superconductivity in a square-lattice altermagnetic metal with $d_{x^2-y^2}$- and $d_{xy}$-type exchange fields. Combining self-consistent equilibrium calculations with microscopic equations of motion for the driven superconducting state, we establish how the symmetry of the exchange field connects the equilibrium pairing landscape to the nonlinear optical response. We find that the two altermagnetic symmetries lead to markedly different superconducting phase diagrams. The $d_{x^2-y^2}$ exchange field strongly suppresses pairing at the van Hove points, whereas the $d_{xy}$ exchange field vanishes at these points, leaving the dominant pairing states largely unaffected. This distinction is reflected in $\Delta_0$ at finite temperature and in the THG response. We also find distinct polarization dependences of the normal-state nonlinear response, arising from the separability properties of the underlying dispersions rather than symmetry-imposed selection rules. In the superconducting state, both systems exhibit enhanced THG near the pair-breaking threshold, $2\omega_{\mathrm p}\simeq 2\Delta_0$, with the charge-density fluctuation contribution dominating over the smaller Higgs-amplitude contribution. These results provide a minimal theoretical reference for understanding symmetry-dependent collective optical phenomena and motivate THz spectroscopy as a probe of the interplay between altermagnetism and superconductivity.

The remainder of the paper is organized as follows. Section~\ref{sec:method} introduces the model and its Bogoliubov--de Gennes (BdG) formulation, together with the density-matrix equations of motion. Section~\ref{sec:phase} presents the equilibrium superconducting phase diagrams and the momentum-resolved pairing kernel. In Sec.~\ref{sec:optical}, we derive the optical current and investigate the nonlinear response, considering the normal-state response in Sec.~\ref{sec:NSR} and the superconducting-state response, including THG and its Higgs and charge-density fluctuation contributions, in Secs.~\ref{sec:SCR} and \ref{sec:THG}. Section~\ref{sec:conclusion} discusses the experimental implications of our results and concludes the paper. Appendixes~\ref{app:equil} and \ref{app:LR} outline the block-diagonal decomposition of the BdG theory into two pseudospin problems and the linear-response calculation of the current.

\section{Model and Methods}\label{sec:method}
\subsection{Model Hamiltonian}\label{sec:model}
We consider the interplay between $d$-wave altermagnetism and spin-singlet $s$-wave superconductivity on a two-dimensional square lattice.
The normal-state Hamiltonian is $\mathcal{H}_0=\sum_{\mathbf{k}\sigma}\zeta_{\sigma,\mathbf{k}}c^{\dagger}_{\mathbf{k}\sigma}c_{\mathbf{k}\sigma}$, with spin-resolved dispersion
\begin{align}
    \zeta_{\sigma,\mathbf{k}}=\zeta_{0,\mathbf{k}}+\sigma_s\,\zeta_{s,\mathbf{k}}\,,\label{eq:zeta-sigma}
\end{align}
where $\sigma=\uparrow,\downarrow$ correspond to $\sigma_s=+,-$, respectively.
The spin-independent dispersion is $\zeta_{0,\mathbf{k}}=-2t_{\mathrm{H}}\left(\cos{k_x}+\cos{k_y}\right)-\mu$, where $t_{\mathrm{H}}$ is the nearest-neighbor hopping amplitude and $\mu$ is the chemical potential. The exchange field of the altermagnetic order is $\zeta_{s,\mathbf{k}}$. We take $t_{\mathrm{H}}=1$ as the unit of energy, the lattice constant $a=1$ as the unit of length, and set $\hbar=k_{\mathrm{B}}=1$.

\begin{figure}[t]
    \centering
    \includegraphics[width=\linewidth]{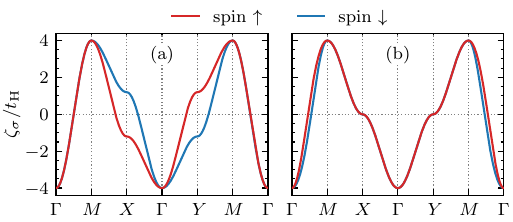}
    \caption{\textbf{Spin-split band structures:} Bands along the high-symmetry path of the BZ for (a)~the $d_{x^2-y^2}$ model, with spin splitting proportional to $\cos k_x-\cos k_y$, and (b)~the $d_{xy}$ model, with spin splitting proportional to $\sin k_x\sin k_y$. The splitting is maximal at X and Y in (a) and vanishes there in (b). Parameters: $t_{\mathrm{AM}}=0.3$ and $\mu=0$.}
    \label{fig:bands_am1_am3}
\end{figure}

We compare two altermagnetic exchange fields with $d_{x^2-y^2}$ and $d_{xy}$ symmetry:
\begin{align}
\zeta_{s,\mathbf{k}} &= 2t_{\mathrm{AM}}\left(\cos k_x - \cos k_y\right) &&(d_{x^2-y^2})\,,\nonumber\\
\zeta_{s,\mathbf{k}} &= 2t_{\mathrm{AM}}\sin k_x\sin k_y &&(d_{xy})\,,
\label{eq:zeta-s}
\end{align}
where $t_{\mathrm{AM}}$ sets the strength of the exchange field. Figure~\ref{fig:bands_am1_am3} shows the resulting spin-split bands. Both fields are even under inversion, so both models are centrosymmetric and their even-order optical responses vanish. Under a fourfold rotation $C_{4z}$, both fields change sign while $\zeta_0$ remains invariant, and hence the rotation interchanges the two spin bands. Each model therefore breaks $C_{4z}$ and time reversal $\mathcal{T}$ separately but preserves their product $C_{4z}\mathcal{T}$. This gives a momentum-dependent spin splitting with zero net magnetization.

The two exchange fields differ at the van Hove points $X=(\pi,0)$ and $Y=(0,\pi)$ of the spin-independent dispersion ($\zeta_0$), where the enhanced density of states favors pairing at half-filling. The $d_{xy}$ field is odd under the mirror reflections $k_x\to-k_x$ and $k_y\to-k_y$ and therefore vanishes at both points. By contrast, the $d_{x^2-y^2}$ field is maximal in magnitude at $X$ and $Y$ [Fig.~\ref{fig:schematic}(a)]. This difference allows us to study how the exchange field symmetry affects singlet pairing and the optical response.

To describe superconductivity, we introduce an attractive interaction $V<0$ in the Cooper channel, and treat it within Bogoliubov--de~Gennes (BdG) mean-field theory~\cite{Coleman2015}, without specifying its microscopic origin.
We consider on-site spin-singlet $s$-wave pairing, with the order parameter $\Delta=(V/\mathcal{V})\sum_{\mathbf{k}}\langle c_{-\mathbf{k}\downarrow}c_{\mathbf{k}\uparrow}\rangle$, where $\mathcal{V}$ is the number of lattice sites. We determine its equilibrium value $\Delta_0$ from the self-consistent gap equation. In the basis defined by the four-component Nambu spinor
\begin{align}
    \Psi_{\mathbf{k}}=\begin{pmatrix}
        c_{\mathbf{k}\uparrow} & c_{\mathbf{k}\downarrow} & c_{-\mathbf{k}\uparrow}^{\dagger} &
        c_{-\mathbf{k}\downarrow}^{\dagger}
    \end{pmatrix}^T \label{eq:nambu-basis}\,,
\end{align}
the BdG Hamiltonian reads
\begin{align}
    \hat{\mathcal{H}}_{\mathrm{BdG},\mathbf{k}} = \begin{pmatrix} \hat{h}_{\mathbf{k}} & \hat{\Delta}_{\mathbf{k}} \\ \hat{\Delta}^\dagger_{\mathbf{k}} & -\hat{h}^T_{-\mathbf{k}} \end{pmatrix}\label{eq:bdg}\,,
\end{align}
where $\hat{h}_{\mathbf{k}}=\zeta_{0,\mathbf{k}}\hat{\sigma}_0+\zeta_{s,\mathbf{k}}\hat{\sigma}_z$ is the normal-state Bloch Hamiltonian and $\hat{\Delta}_{\mathbf{k}}=i\hat{\sigma}_y\Delta$ is the singlet pairing matrix.

\subsection{Electromagnetic Coupling and Equations of Motion}\label{sec:eom}
We consider a normally incident light pulse with an in-plane electric field $\mathbf{E}(t)=-\partial_t\mathbf{A}(t)$  [Fig.~\ref{fig:schematic}(b)]. The field couples to the electrons through the Peierls substitution $\mathbf{k}\to\mathbf{k}-e\mathbf{A}(t)$ in the normal-state dispersions.
For on-site pairing, the field enters the pairing term only through the self-consistent order parameter $\Delta(t)$. The density matrix $\hat{\rho}_{\mathbf{k}}(t)$ then evolves according to the Liouville--von Neumann equation (LVNE)
\begin{align}
    \dot{\hat{\rho}}_{\mathbf{k}}(t)=-i\bigl[\hat{\mathcal{H}}_{\mathrm{BdG},\mathbf{k}}(t),\hat{\rho}_{\mathbf{k}}(t)\bigr]\,,\label{eq:lvne}
\end{align}
where the time-dependent BdG Hamiltonian $\hat{\mathcal{H}}_{\mathrm{BdG},\mathbf{k}}(t)$ follows from Eq.~\eqref{eq:bdg} with $\hat{h}_{\mathbf{k}}\to\hat{h}_{\mathbf{k}-e\mathbf{A}(t)}$, $\hat{h}^T_{-\mathbf{k}}\to\hat{h}^T_{-\mathbf{k}-e\mathbf{A}(t)}$, and $\Delta\to\Delta(t)$. The initial density matrix $\hat{\rho}_{\mathbf{k}}(0)$ is diagonal in the equilibrium quasiparticle eigenbasis of the BdG Hamiltonian $\hat{\mathcal{H}}_{\mathrm{BdG},\mathbf{k}}$, with Fermi--Dirac occupations for the four BdG eigenvalues. We solve Eq.~\eqref{eq:lvne} numerically to all orders in $\mathbf{A}$ and update $\Delta(t)$ self-consistently at every time step. This approach retains the full nonlinear response within time-dependent BdG mean-field theory. The resulting current density is
\begin{equation}
    \boldsymbol{\mathfrak{J}}(t)=\frac{1}{\mathcal{V}}\sum_{\mathbf{k}} \boldsymbol{\mathcal{J}}_{\mathbf{k}}(t)\,,\qquad \boldsymbol{\mathcal{J}}_{\mathbf{k}}(t)=\frac{e}{2}\mathrm{Tr}\bigl[\hat{\rho}_{\mathbf{k}}(t)\,\hat{\mathbf{v}}_{\mathbf{k}}(t)\bigr]\,,
    \label{eq:total_current}
\end{equation}
where $\hat{\mathbf{v}}_{\mathbf{k}}(t)=-e^{-1}\partial\hat{\mathcal{H}}_{\mathrm{BdG},\mathbf{k}}(t)/\partial\mathbf{A}$ is the velocity vertex and the factor $\tfrac12$ accounts for the doubling of the Nambu basis.

For an analytical solution at weak driving, we expand $4\times4$ matrices in the isospin basis $\hat{\Gamma}^i_j=\hat{\tau}^i \otimes \hat{\sigma}_j$ ($i,j=0,\dots,3$), where $\hat{\tau}^i$ acts in Nambu (particle--hole) space and $\hat{\sigma}_j$ in spin space. These sixteen matrices, including the identity $\hat{\Gamma}^0_0$, form the $\mathrm{U}(4)$ generator basis. The state is then described by the expectation values $\langle\hat{\Gamma}^i_j\rangle_{\mathbf{k}}(t)=\frac12\mathrm{Tr}[\hat{\rho}_{\mathbf{k}}(t)\,\hat{\Gamma}^i_j]$, which separate the charge, spin, and pairing sectors. For spin-singlet pairing, the equations of motion close on eight of the sixteen generators, and Eq.~\eqref{eq:lvne} reduces to two decoupled pseudospin (Bloch) equations, one for each of the pairs $(\mathbf{k}\uparrow,-\mathbf{k}\downarrow)$ and $(\mathbf{k}\downarrow,-\mathbf{k}\uparrow)$
(Appendix~\ref{app:equil}). We linearize these equations around equilibrium by writing $\Delta(t)=\Delta_0+\delta\Delta(t)$ and $\langle\hat{\Gamma}^i_j\rangle_{\mathbf{k}}(t)=\langle\hat{\Gamma}^i_j\rangle_{\mathbf{k}}(0)+\delta\langle\hat{\Gamma}^i_j\rangle_{\mathbf{k}}(t)$. The real and imaginary parts of $\delta\Delta(t)=\delta\Delta'(t)+i\,\delta\Delta''(t)$ describe the amplitude and phase fluctuations, respectively. The field enters through sums and differences of the dispersions at $\mathbf{k}\mp e\mathbf{A}(t)$
\begin{align}
    \zeta_{\alpha,\mathbf{k}-e\mathbf{A}(t)}\pm\zeta_{\alpha,\mathbf{k}+e\mathbf{A}(t)}=(1\pm1)\,\zeta_{\alpha,\mathbf{k}}+\delta\zeta^{\pm}_{\alpha,\mathbf{k}}(t) \label{eq:linearization}
\end{align}
for $\alpha=0,s$. The difference and sum are odd and even in $\mathbf A$, respectively. To leading order, the difference $\delta\zeta^-_{\alpha,\mathbf{k}}=-2e\mathbf{A}\cdot\mathbf{v}_{\alpha,\mathbf{k}}$ is linear in the field, whereas the sum $\delta\zeta^+_{\alpha,\mathbf{k}}=e^2(\mathbf{A}\cdot\nabla_{\mathbf{k}})^2\zeta_{\alpha,\mathbf{k}}$ is quadratic, with $\mathbf{v}_{\alpha,\mathbf{k}}=\nabla_{\mathbf{k}}\zeta_{\alpha,\mathbf{k}}$. The corresponding velocity corrections, $\delta\mathbf{v}^{\pm}_{\alpha,\mathbf{k}}=\nabla_{\mathbf{k}}\delta\zeta^{\pm}_{\alpha,\mathbf{k}}$, determine how the charge and spin components of the density matrix contribute to the current.

\begin{figure}[t]
    \centering
    \includegraphics[width=0.99\linewidth]{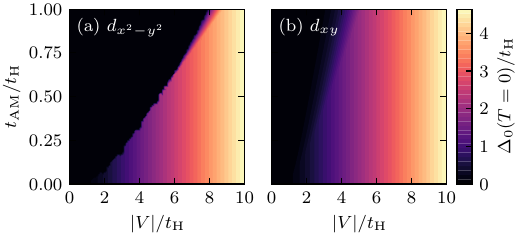}
    \caption{\textbf{Zero-temperature phase diagrams:} Equilibrium gap $\Delta_0$ (color) of the spin-singlet $s$-wave state versus the pairing interaction $V$ and the exchange strength $t_{\mathrm{AM}}$ for (a)~the $d_{x^2-y^2}$ and (b)~the $d_{xy}$ model at $\mu=0$. In (a), $\Delta_0$ drops abruptly to zero at a critical value $t_{\mathrm{AM,c}}$. In (b), $\Delta_0$ decreases gradually and continuously with $t_{\mathrm{AM}}$.}
    \label{fig:phase_tricontour_plot}
\end{figure}

\section{Equilibrium Phase Diagram}\label{sec:phase}
Figure~\ref{fig:phase_tricontour_plot} shows the low-temperature ($T\simeq0$) superconducting phase diagram in the $t_{\mathrm{AM}}$--$V$ plane at half-filling ($\mu=0$). The altermagnetic exchange field introduces a momentum-dependent energy mismatch between the opposite-spin pairing partners, which can suppress spin-singlet superconductivity. The extent of this suppression depends crucially on the symmetry of the exchange field.

\begin{figure}[t]
    \centering
    \includegraphics[width=\linewidth]{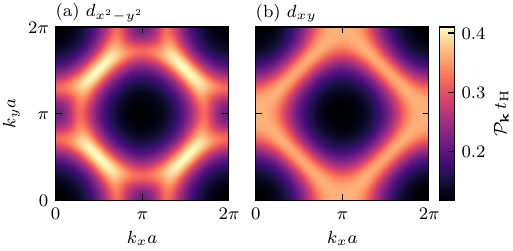}
    \caption{\textbf{Pairing kernel in momentum space:} Kernel $\mathcal{P}_{\mathbf{k}}$ of the gap equation for (a)~the $d_{x^2-y^2}$ and (b)~the $d_{xy}$ model. Bright regions contribute most to pairing. Near the van Hove points X and Y, the pairing weight is suppressed in (a), where the exchange field is maximal in magnitude, and preserved in (b), where it vanishes. Parameters: $t_{\mathrm{AM}}=0.3$, $T=0.2$, $V=-4$, and $\mu=0$.}
    \label{fig:dos_cont}
\end{figure}

The equilibrium superconducting order parameter $\Delta_0$ satisfies the self-consistent gap equation for the spin-singlet $s$-wave pairing (Appendix~\ref{app:equil}),
\begin{align}
    1 = -\frac{V}{\mathcal{V}} \sum_{\mathbf{k}}\mathcal{P}_{\mathbf{k}}\,, \label{eq:sce}
\end{align}
with the pairing kernel $\mathcal{P}_{\mathbf{k}}=x_{\mathbf{k}}/(2E_{\mathbf{k}})$, the BCS quasiparticle energy $E_{\mathbf{k}}=\sqrt{\Delta_0^2+\zeta_{0,\mathbf{k}}^2}$, and the thermal factor
\begin{align}
    x_{\mathbf{k}}=\frac{\sinh(\beta E_{\mathbf{k}})}{\cosh\left[\beta \zeta_{s,\mathbf{k}}\right] + \cosh(\beta E_{\mathbf{k}})}\,,\label{eq:xk}
\end{align}
where $\beta=1/T$. We compute the phase diagram on an $N_k\times N_k$ momentum grid with $N_k=300$ and verify the convergence of the self-consistent gap $\Delta_0$ with respect to the grid size. The pairing kernel $\mathcal{P}_{\mathbf{k}}$ measures how much each momentum state contributes to the gap equation. While the factor $1/(2E_\mathbf{k})$, set by the spin-independent dispersion alone, gives the largest weight to states near the Fermi surface, $x_\mathbf{k}$ accounts for the thermal quasiparticle occupations in the presence of the altermagnetic exchange field. Figure~\ref{fig:dos_cont} shows $\mathcal{P}_{\mathbf{k}}$ for both models, with bright (dark) regions contributing strongly (weakly) to pairing.

The physical significance of $x_{\mathbf{k}}$ is particularly transparent in the limit $T\to0$, where it becomes a step function $x_{\mathbf{k}}\to\Theta\bigl(E_{\mathbf{k}}-|\zeta_{s,\mathbf{k}}|\bigr)$. The states with $|\zeta_{s,\mathbf{k}}|>E_{\mathbf{k}}$ are blocked from contributing to the gap equation. The exchange field therefore partitions the Brillouin zone (BZ) into pairing-active and pairing-blocked regions. This blocking can be understood from the quasiparticle spectrum. In the \((\mathbf k\uparrow,-\mathbf k\downarrow)\) pairing sector, the BdG eigenvalues are \(\zeta_{s,\mathbf k}\pm E_{\mathbf k}\), so that the exchange field acts as a momentum-dependent Zeeman field. The boundaries of the pairing-blocked regions, defined by \(|\zeta_{s,\mathbf k}|=E_{\mathbf k}\), constitute Bogoliubov Fermi surfaces~\cite{PhysRevB.111.054501}. The effect of this blocking depends
crucially on where it occurs in momentum space. At half-filling, the dominant contribution to the gap equation in the absence of altermagnetism originates from the vicinity of the van Hove points $X$ and $Y$ (the midpoints of the zone edges in Fig.~\ref{fig:dos_cont}), where the density of states of the spin-independent dispersion $\zeta_{0,\mathbf{k}}$ is strongly enhanced.

For the $d_{x^2-y^2}$ model, the exchange field vanishes along the BZ diagonals and reaches its maximum magnitude at $X$ and $Y$ [Fig.~\ref{fig:bands_am1_am3}(a)]. Increasing $t_{\mathrm{AM}}$ therefore preferentially suppresses pairing near the van Hove points, rapidly reducing the available pairing phase space [Fig.~\ref{fig:dos_cont}(a)]. In contrast, the $d_{xy}$ exchange field vanishes along $k_x=0,\pi$ and $k_y=0,\pi$, leaving the states at $X$ and $Y$ spin degenerate [Fig.~\ref{fig:bands_am1_am3}(b)]. The suppression of pairing develops primarily away from the van Hove points [Fig.~\ref{fig:dos_cont}(b)], making superconductivity considerably more robust against altermagnetism. This distinction underlies the contrasting phase diagrams in Fig.~\ref{fig:phase_tricontour_plot}.

\begin{figure}[t]
    \centering
    \includegraphics[width=\linewidth]{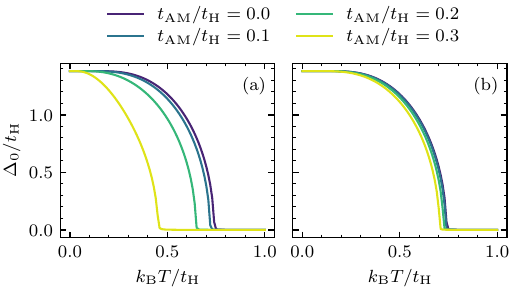}
    \caption{\textbf{Temperature dependence of $\Delta_0$:} Self-consistent $\Delta_0(T)$ for several values of $t_{\mathrm{AM}}$ for (a)~the $d_{x^2-y^2}$ and (b)~the $d_{xy}$ model. At $T=0$, $\Delta_0$ hardly depends on $t_{\mathrm{AM}}$, whereas $T_{\mathrm{c}}$ decreases with increasing $t_{\mathrm{AM}}$, strongly in (a) and weakly in (b). Parameters: $V=-4$ and $\mu=0$.}
    \label{fig:gap_vs_T}
\end{figure}

We note that equal values of \(t_{\mathrm{AM}}\) do not correspond to equal maximum spin splittings in the two models. On the half-filled Fermi surface of the spin-independent band,
\begin{align}
\max_{\mathbf k}|\zeta_{s,\mathbf k}|
=
\begin{cases}
4t_{\mathrm{AM}}, & d_{x^2-y^2},\\
2t_{\mathrm{AM}}, & d_{xy}.
\end{cases}
\end{align}
For both models, as long as $\max_{\mathbf k}|\zeta_{s,\mathbf k}|<\Delta_0$, no momentum states are blocked at $T=0$ and the self-consistent $\Delta_0$ remains independent of $t_{\mathrm{AM}}$ [Fig.~\ref{fig:gap_vs_T}]. For $V=-4$, the zero-field gap is $\Delta_0\simeq1.38$, corresponding to nominal pair-blocking thresholds of $t_{\mathrm{AM}}\simeq0.345$ and $0.69$ for the $d_{x^2-y^2}$ and $d_{xy}$ models, respectively. While the factor of two between these thresholds follows from the normalization of the exchange fields, the different locations of their nodes relative to the van Hove points are dictated by symmetry.

At finite temperatures, quasiparticles whose energy is lowered by the Zeeman shift are thermally excited and reduce the gap $\Delta_0$. For the $d_{x^2-y^2}$ model, the lowest quasiparticle energy occurs at $X$ and $Y$, where $\zeta_{0,\mathbf{k}}=0$ and $|\zeta_{s,\mathbf{k}}|=4t_{\mathrm{AM}}$, and equals $\Delta_0-4t_{\mathrm{AM}}$. For $t_{\mathrm{AM}}=0.3$ and $T=0.2$, the self-consistent gap $\Delta_0=1.213$ only slightly exceeds $4t_{\mathrm{AM}}=1.2$. This lowest energy therefore almost vanishes, and the system is close to forming Bogoliubov Fermi surfaces around $X$ and $Y$.

Figure~\ref{fig:gap_vs_T} shows the temperature dependence of $\Delta_0$ for several values of $t_{\mathrm{AM}}$.
While $\Delta_0$ at $T=0$ varies only weakly with $t_{\mathrm{AM}}$, the mean-field transition temperature $T_{\mathrm{c}}$ decreases with increasing $t_{\mathrm{AM}}$, much more strongly for the $d_{x^2-y^2}$ model than for the $d_{xy}$ model. In two dimensions, the actual transition is of Berezinskii--Kosterlitz--Thouless type~\cite{Berezinskii1971,KosterlitzThouless1973} and occurs below the mean-field $T_{\mathrm{c}}$~\cite{BeasleyMooijOrlando1979,HalperinNelson1979}.

In this work, we restrict our analysis to pairing with zero center-of-mass momentum ($\mathbf Q=0$)~\cite{PhysRevB.108.184505}. For all parameter sets considered in our nonequilibrium calculations, we verify that the uniform superconducting state has a lower mean-field free energy than both the normal state and the single-$\mathbf Q$ Fulde–Ferrell states. For the $d_{x^2-y^2}$ model, the superconducting order parameter drops discontinuously to zero at a critical exchange strength $t_{\mathrm{AM,c}}$ [Fig.~\ref{fig:phase_tricontour_plot}(a)], consistent with a first-order transition at both $T=0$ and $T=0.2$.

The contrasting momentum dependence of the pairing kernel in the two models also has important consequences for their nonequilibrium optical response.

\section{Optical Current Response}\label{sec:optical}

The nonlinear optical response provides an experimental probe of the field-induced dynamics of the superconducting condensate through the emitted radiation. To understand the microscopic contributions to this response, we express the current density in Eq.~\eqref{eq:total_current} in terms of the spin-resolved occupations,
\begin{align}
    \boldsymbol{\mathfrak{J}}(t)&=\frac{e}{\mathcal{V}}\sum_{\mathbf{k}\sigma}\mathbf{v}_{\sigma,\mathbf{k}-e\mathbf{A}(t)}\langle n_{\mathbf{k}\sigma}\rangle(t)\,.
\end{align}
Here $\mathbf{v}_{\sigma,\mathbf{k}}=\mathbf{v}_{0,\mathbf{k}}+\sigma_s\mathbf{v}_{s,\mathbf{k}}$ is the spin-resolved group velocity and $\langle n_{\mathbf{k}\sigma}\rangle$ is the corresponding occupation. Expressing the occupations in the isospin basis $\hat\Gamma^i_j$ introduced in Sec.~\ref{sec:eom} allows us to separate the charge and spin contributions to the current.
Splitting $\langle\hat{\Gamma}^i_j\rangle$ into their equilibrium values and the deviation $\delta\langle\hat{\Gamma}^i_j\rangle$ (Sec.~\ref{sec:eom}), we write the current as $\boldsymbol{\mathfrak{J}}(t)=\boldsymbol{\mathfrak{J}}_0(t)+\delta\boldsymbol{\mathfrak{J}}(t)$. The instantaneous current $\boldsymbol{\mathfrak{J}}_0(t)$ arises from the field dependence of the velocity vertex evaluated with the equilibrium density matrix. The dynamical correction $\delta\boldsymbol{\mathfrak{J}}(t)$ accounts for the field-induced redistribution of quasiparticles and the evolution of superconducting correlations. Solving the linearized equations of motion in frequency space (Appendix~\ref{app:LR}), we obtain
\begin{align}
\delta\boldsymbol{\mathfrak{J}}(\omega)
= -\frac{e}{\mathcal V}\sum_{\mathbf k}
\frac{x_{\mathbf k}\Delta_0}{E_{\mathbf k}}
\int d\omega'
\frac{
\boldsymbol{\mathcal K}_{s,\mathbf k}(\omega,\omega')
+\boldsymbol{\mathcal K}_{0,\mathbf k}(\omega,\omega')
}{4E_{\mathbf k}^2-\omega'^2},
\label{eq:current-fluctuatioon}
\end{align}
where the spin-dependent and spin-independent contributions are given by
\begin{align}
\boldsymbol{\mathcal K}_{s,\mathbf k}(\omega,\omega')
={}&\Delta_0\big[2\mathbf{v}_{s,\mathbf k}\delta(\Omega)
+\delta\mathbf{v}_{s,\mathbf k}^{+}(\Omega)\big]
\delta\zeta_{s,\mathbf k}^{-}(\omega') \;, \\
\boldsymbol{\mathcal K}_{0,\mathbf k}(\omega,\omega')
={}&\delta\mathbf{v}_{0,\mathbf k}^{-}(\Omega)
\big[i\omega'\delta\Delta''(\omega')
+ \Delta_0\,\delta\zeta_{0,\mathbf k}^{+}(\omega') \nonumber\\
&~~~~~~~~~~~~-2\zeta_{0,\mathbf k}\delta\Delta'(\omega')\big] \;,
\end{align}
with \(\Omega=\omega-\omega'\).
Here, $\Delta_0$ is the equilibrium gap obtained from Eq.~\eqref{eq:sce} at temperature $T$. The frequency-dependent quantities in Eq.~\eqref{eq:current-fluctuatioon} are the Fourier transforms of the deviations defined in Sec.~\ref{sec:eom}, and the convolution integrals arise from products of time-dependent quantities.

\begin{figure}[t]
    \centering
    \includegraphics[width=\linewidth]{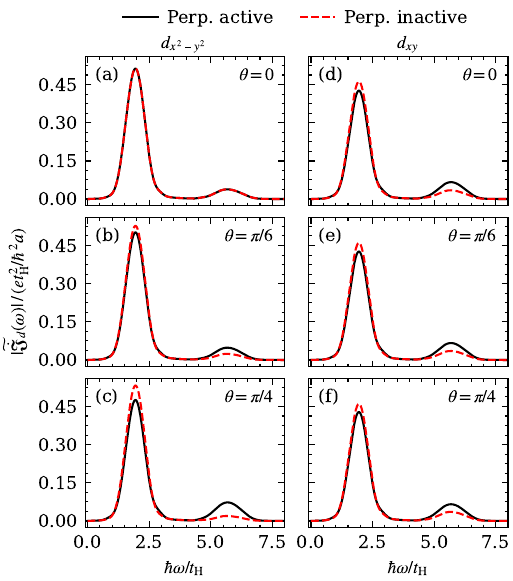}
    \caption{\textbf{Normal-state polarization dependence:} Amplitude spectra $|\widetilde{\dot{\mathfrak{J}}}_d(\omega)|$ of the current along $\hat{\mathbf u}$ for the $d_{x^2-y^2}$ model (a)--(c) and the $d_{xy}$ model (d)--(f), at $\theta=0$, $\pi/6$, and $\pi/4$, respectively. Perp.\ active and Perp.\ inactive denote the presence and absence of the perpendicular pump component, respectively. The spectra are identical only for the $d_{x^2-y^2}$ model at $\theta=0$ in (a). Parameters are $t_{\mathrm{AM}}=1.0$, $T=0$, $V=-4$, $\mu=0$, $A_{0,\mathrm{p}}=1.0$, and $\omega_{\mathrm{p}}\approx1.885$. At these parameters, the $d_{xy}$ model is superconducting [Fig.~\ref{fig:phase_tricontour_plot}(b)], while its normal state is obtained by setting $\Delta(t)=0$.}
    \label{fig:NS-diff}
\end{figure}

\subsection{Normal-State Response}\label{sec:NSR}
In the normal state, where $\Delta(t)=0$, the density matrix retains its equilibrium value throughout the collisionless dynamics, so that $\delta\langle\hat{\Gamma}^i_j\rangle=0$ (Appendix~\ref{app:LR}). The current therefore reduces to the instantaneous contribution $\boldsymbol{\mathfrak{J}}_0(t)$, which is nonlinear in the vector potential $\mathbf{A}$. This contribution describes the intraband response of the spin-resolved bands arising from Bloch acceleration, previously studied in normal-state $d$-wave altermagnets~\cite{PhysRevB.114.105128}. It also serves as the reference against which the additional contributions arising in the superconducting state are identified.

To investigate the polarization dependence of the optical response, we consider a linearly polarized pump along $\hat{\mathbf u}$, with an optional additional pump component along the perpendicular direction $\hat{\mathbf u}_{\perp}$. The two unit vectors are defined as $\hat{\mathbf u}=\cos{\theta}\hat{\mathbf x}+\sin{\theta}\hat{\mathbf y}$ and $\hat{\mathbf u}_{\perp}=-\sin{\theta}\hat{\mathbf x}+\cos{\theta}\hat{\mathbf y}$. We consider a vector potential of the form $\mathbf{A}(t)=A_{\mathrm{p}}(t)(\hat{\mathbf u}+s\,\hat{\mathbf u}_{\perp})$, where $s=0$ and $1$ correspond to the absence and presence of the perpendicular pump component, respectively.
  Throughout this work, we use a five-cycle pump pulse, $A_{\mathrm{p}}(t)=A_{0,\mathrm{p}}\sin^2[\omega_{\mathrm p} t/(2n)]\sin(\omega_{\mathrm p} t)$ with $n=5$. We project the current onto $\hat{\mathbf u}$, defining $\mathfrak{J}_d(t)=\boldsymbol{\mathfrak{J}}(t)\cdot \hat{\mathbf u}$, and obtain the amplitude spectrum $|\widetilde{\dot{\mathfrak{J}}}_d(\omega)|$ from the Fourier transform of its time derivative $\dot{\mathfrak{J}}_d(t)$.
Figure~\ref{fig:NS-diff} shows the resulting spectra obtained from the full nonlinear time evolution. For all time-dependent simulations, we set $e=1$ and integrate Eq.~\eqref{eq:lvne} on a $200\times200$ momentum grid using a fourth-order commutator-free Magnus propagator~\cite{BlanesMoan2006} with a step $\delta t=0.01$.

The two altermagnetic models exhibit markedly different polarization dependences. For the $d_{x^2-y^2}$ model, the projected current at $\theta=0$ (pump polarized along the $\hat{\mathbf{x}}$ direction) is completely insensitive to the perpendicular pump component [Fig.~\ref{fig:NS-diff}(a)]. This sensitivity increases with crystal rotation and is strongest at $\theta=\pi/4$ [Figs.~\ref{fig:NS-diff}(b) and \ref{fig:NS-diff}(c)]. In contrast, the $d_{xy}$ model exhibits a finite sensitivity to the perpendicular component for all polarization angles, including $\theta=0$ [Figs.~\ref{fig:NS-diff}(d)–\ref{fig:NS-diff}(f)].

This distinction originates from the separability of the spin-resolved dispersion along the two orthogonal polarization directions. When the dispersion is a sum of two terms, each depending on only one of the two orthogonal momentum components, the perpendicular field drops out of the projected current. This property is not a symmetry-imposed selection rule. In the absence of spin--orbit coupling, both models possess the same square-lattice symmetry in the charge sector, with spatial operations that reverse the exchange field accompanied by a spin flip. Their third-order charge-response tensors therefore have the same symmetry constraints. In particular, a symmetry-allowed next-nearest-neighbor hopping would generally remove the separability of the $d_{x^2-y^2}$ model at $\theta=0$.

For the $d_{x^2-y^2}$ model, the spin-resolved dispersion,
\begin{align}
    \zeta_{\sigma,\mathbf{k}} &= -2(t_{\mathrm{H}} - \sigma_s t_{\mathrm{AM}})\cos k_x \nonumber\\
    &\quad - 2(t_{\mathrm{H}} + \sigma_s t_{\mathrm{AM}})\cos k_y - \mu \;,\nonumber
\end{align}
is separable in $k_x$ and $k_y$. Consequently, the velocity $v_{\sigma,x} = \partial_{k_x}\zeta_{\sigma,\mathbf{k}}$ is independent of \(k_y\). Since the occupations retain their equilibrium values in the normal state, the perpendicular field $A_y(t)$ does not contribute to the $x$-projected current, $(e/\mathcal{V})\sum_{\mathbf{k}\sigma}\partial_{k_x}\zeta_{\sigma,\mathbf{k}-e\mathbf{A}}\langle n_{\mathbf{k}\sigma}\rangle$. The $y$ component of the pump is thus invisible in the $x$-projected current, and the same argument applies upon interchanging $x$ and $y$.
In a coordinate frame rotated by $45^{\circ}$, with momentum components $k_{d1}$ and $k_{d2}$, the dispersion becomes
\begin{subequations}
    \label{eq:dx2-y2_dispersion}
    \begin{align}
        \zeta_{0,\mathbf{k}} &= -4t_{\mathrm{H}} \cos\left(\frac{k_{d1}}{\sqrt{2}}\right)\cos\left(\frac{k_{d2}}{\sqrt{2}}\right) - \mu \,, \\
        \zeta_{s,\mathbf{k}} &= 4t_{\mathrm{AM}} \sin\left(\frac{k_{d1}}{\sqrt{2}}\right)\sin\left(\frac{k_{d2}}{\sqrt{2}}\right)\,,
    \end{align}
\end{subequations}
which is not separable in $k_{d1}$ and $k_{d2}$. The velocity along $d_1$ therefore depends on $k_{d2}$, allowing the perpendicular field $A_{d2}(t)$ to modify the current along $d_1$. Thus, for the $d_{x^2-y^2}$ model, the polarization dependence of the current is governed by whether the dispersion remains separable in the chosen coordinate system.

For the $d_{xy}$ model, the exchange field $2t_{\mathrm{AM}}\sin k_x\sin k_y$ is nonseparable in the original coordinates. Even at $\theta=0$, the $x$ component of the velocity ($v_x$) contains the term $2\sigma_s t_{\mathrm{AM}}\cos(k_x-eA_x)\sin(k_y - eA_y)$, which couples the projected current to the perpendicular field ($A_y$). In the rotated frame, the $d_{xy}$ model has
\begin{subequations}
    \begin{align}
        \zeta_{0,\mathbf{k}} &= -4t_{\mathrm{H}} \cos\left(\frac{k_{d1}}{\sqrt{2}}\right)\cos\left(\frac{k_{d2}}{\sqrt{2}}\right) - \mu \,, \\
        \zeta_{s,\mathbf{k}} &= t_{\mathrm{AM}}\left[\cos(\sqrt{2}k_{d2}) - \cos(\sqrt{2}k_{d1})\right]\,.
    \end{align}
\end{subequations}
Although the exchange field $\zeta_s$ is now separable, the spin-independent dispersion $\zeta_0$ remains nonseparable. The projected current is therefore sensitive to the perpendicular field in both the axial and diagonal directions.

\subsection{Superconducting-State Response}\label{sec:SCR}
In the normal state, the current response vanishes once the pump pulse ends. In the superconducting state, however, the pulse redistributes quasiparticles and partially depletes the condensate, leaving the system in a long-lived nonequilibrium state. The superconducting order parameter subsequently approaches an asymptotic value $\Delta_\infty$~\cite{VolkovKogan1974}. The nonlinear optical response thus reflects both the underlying electronic structure and the dynamics of the order parameter.

We write the time-dependent superconducting order parameter as $\Delta(t)=\Delta_0+\delta\Delta'(t)+i\delta\Delta''(t)$, where $\Delta_0$ is the real equilibrium gap. At half-filling ($\mu=0$), particle–hole symmetry decouples the amplitude and phase fluctuations at linear order~\cite{Pekker2015,annurev_conmatphys_031119_050813}. For the excitation considered here, $\delta\Delta''(t)=0$, and hence the order-parameter dynamics is governed by the amplitude (Higgs) sector. Together with the field-induced redistribution of quasiparticles, this dynamics enters the current only through the dynamical correction $\delta\boldsymbol{\mathfrak{J}}$ of Eq.~\eqref{eq:current-fluctuatioon}. After the transient oscillations decay, $\delta\Delta'(t)\rightarrow\Delta_\infty-\Delta_0$. We neglect long-range Coulomb interactions, which modify the phase-mode dispersion through the Anderson–Higgs mechanism~\cite{PhysRev.112.1900,PhysRev.130.439}.

The linearized equations of motion yield the amplitude fluctuation (Appendix~\ref{app:LR})
\begin{align}
    \label{eq:delta-fluctuation}
    \delta \Delta'(\omega) &= \frac{V}{\mathcal{V}} \sum_{\mathbf{k}} \frac{x_{\mathbf{k}} \zeta_{0,\mathbf{k}}}{E_{\mathbf{k}} \left(4E_{\mathbf{k}}^2-\omega^2\right)} \\
    \times&\left[\Delta_0 \left(\delta\zeta^-_{s,\mathbf{k}}(\omega) + \delta\zeta^+_{0,\mathbf{k}}(\omega)\right) - 2\zeta_{0,\mathbf{k}}\,\delta\Delta'(\omega)\right]
  \;. \nonumber
\end{align}
The thermal factor $x_{\mathbf k}$ determines the momentum-resolved contribution to the amplitude response, while the denominator $4E_{\mathbf k}^2-\omega^2$ reflects the two-quasiparticle excitation spectrum. At half-filling, the lower edge of this continuum occurs at $\min_{\mathbf k}2E_{\mathbf k}=2\Delta_0$. The amplitude response is strongly enhanced near this threshold, corresponding to the characteristic Higgs-mode energy $\omega_{\mathrm H}\simeq2\Delta_0$.

The contribution proportional to $\delta\zeta_{s,\mathbf k}^{-}$ in Eq.~\eqref{eq:delta-fluctuation} is odd in momentum and vanishes upon integration over the BZ. Within the linearized treatment, the altermagnetic exchange field therefore enters the amplitude response through the thermal factor $x_{\mathbf k}$ and the equilibrium gap $\Delta_0$. The amplitude mode is driven by the quadratic term $\delta\zeta_{0,\mathbf k}^{+}\propto A^2(t)$, which contains both a zero-frequency component and a component at $2\omega_{\mathrm p}$ for a nearly monochromatic pump. Resonant excitation occurs when $2\omega_{\mathrm p}\simeq\omega_{\mathrm H}$.

\begin{figure}[t]
    \centering
    \includegraphics[width=\linewidth]{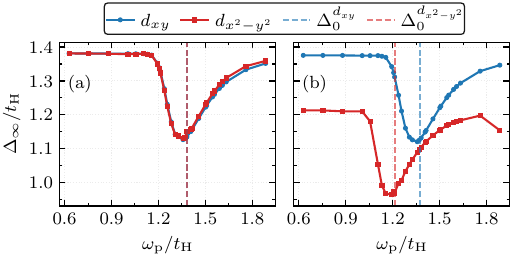}
    \caption{\textbf{Pump-induced depletion of the order parameter:} Asymptotic order parameter $\Delta_{\infty}$ after the pulse versus pump frequency $\omega_{\mathrm{p}}$ for the $d_{xy}$ (blue circles) and $d_{x^2-y^2}$ (red squares) models at (a)~$T=0$ and (b)~$T=0.2$. Vertical dashed lines mark the equilibrium gaps $\Delta_0$. The depletion is strongest near $\omega_{\mathrm{p}}\simeq\Delta_0$. At $T=0.2$, the $d_{x^2-y^2}$ model, with its smaller $\Delta_0$, has a lower $\Delta_\infty$ and its minimum at lower $\omega_{\mathrm{p}}$. Parameters: $t_{\mathrm{AM}}=0.3$, $V=-4$, $\mu=0$, $A_{0,\mathrm{p}}=0.5$, $\theta=0$, and $s=0$.}
    \label{fig:delta-diff_T0_vs_T02}
\end{figure}

Figure~\ref{fig:delta-diff_T0_vs_T02} shows the asymptotic order parameter $\Delta_\infty$ as a function of the pump frequency, obtained from the full nonlinear time evolution. The condensate depletion is strongest near the amplitude resonance, resulting in a minimum in $\Delta_\infty(\omega_{\mathrm p})$. At $T=0$, the two models have identical $\Delta_0$ and exhibit nearly indistinguishable frequency dependences [Fig.~\ref{fig:delta-diff_T0_vs_T02}(a)]. At $T=0.2$, the stronger thermal suppression of $\Delta_0$ in the $d_{x^2-y^2}$ model leads to a smaller $\Delta_\infty$ and shifts the minimum toward lower pump frequencies [Fig.~\ref{fig:delta-diff_T0_vs_T02}(b)].

\begin{figure}[t]
    \centering
    \includegraphics[width=\linewidth]{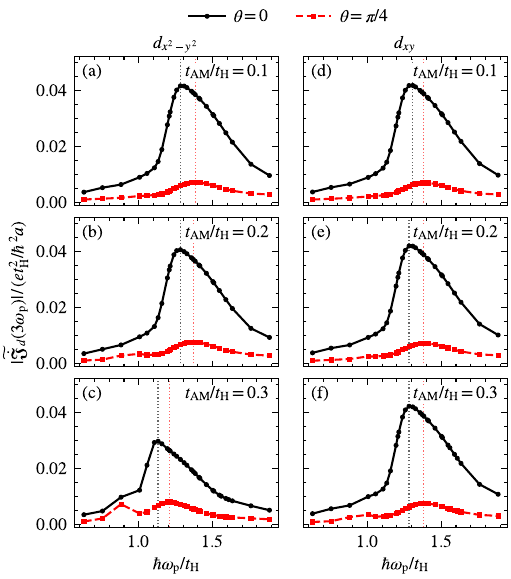}
    \caption{\textbf{Third-harmonic amplitude versus pump frequency:} THG amplitude $|\widetilde{\dot{\mathfrak{J}}}_{d}(3\omega_{\mathrm{p}})|$ for the $d_{x^2-y^2}$ (a)--(c) and $d_{xy}$ (d)--(f) models at $t_{\mathrm{AM}}=0.1$, $0.2$, and $0.3$ (top to bottom), for $\theta=0$ (black circles) and $\theta=\pi/4$ (red squares). Dotted lines mark the peak positions. For $\theta=0$, the $d_{x^2-y^2}$ peak drops and moves to lower $\omega_{\mathrm{p}}$ at $t_{\mathrm{AM}}=0.3$, whereas the $d_{xy}$ peak hardly changes. Parameters: $T=0.2$, $V=-4$, $\mu=0$, $A_{0,\mathrm{p}}=0.5$, and $s=0$. The equilibrium gaps are $\Delta_0=1.377$, $1.362$, and $1.213$ ($d_{x^2-y^2}$) and $1.379$, $1.378$, and $1.376$ ($d_{xy}$) for $t_{\mathrm{AM}}=0.1$, $0.2$, and $0.3$, respectively.}
    \label{fig:THZ_vs_omegaP_tAM}
\end{figure}
The microscopic origin of this depletion can be understood from the anomalous pair correlator $\mathcal F_{\mathbf k}(t)=\langle c_{\mathbf k\uparrow}c_{-\mathbf k\downarrow}\rangle(t)$, which obeys the equation of motion
\begin{align}
    \frac{d}{dt}\mathcal{F}_{\mathbf{k}}(t) &= i\left[\Delta(t)\mathcal{Q}_{\mathbf{k}}(t)-\Sigma_{\mathbf{k}}(t)\,\mathcal{F}_{\mathbf{k}}(t)\right] \;,
    \label{eq:F-eom}
\end{align}
with $\mathcal{Q}_{\mathbf{k}}(t)=1-n_{\mathbf{k}\uparrow}(t)-n_{-\mathbf{k}\downarrow}(t)$ and the instantaneous pair energy
\begin{align}
    \Sigma_{\mathbf{k}}(t)={}&\zeta_{\uparrow,\mathbf{k}-e\mathbf{A}}+\zeta_{\downarrow,-\mathbf{k}-e\mathbf{A}} \nonumber\\
    =            {}&2\zeta_{0,\mathbf{k}}+\delta\zeta^+_{0,\mathbf{k}}(t)+\delta\zeta^-_{s,\mathbf{k}}(t)\,.
    \label{eq:pair-energy}
\end{align}
The quadratic contribution $\delta\zeta^+_{0,\mathbf{k}}\propto A^2(t)$ oscillates at $2\omega_{\mathrm{p}}$, and resonantly drives pair correlations when $2\omega_{\mathrm p}\simeq2E_{\mathbf k}$. After the pulse, the excited pairs evolve at different frequencies $2E_{\mathbf k}$, with $E_{\mathbf k}$ evaluated with the asymptotic gap $\Delta_\infty$, leading to dephasing~\cite{PhysRevA.91.033628}. Consequently, the self-consistent order parameter, $\Delta(t)=-(V/\mathcal{V})\sum_{\mathbf{k}}\mathcal{F}_{\mathbf{k}}(t)$ (Sec.~\ref{sec:model}), approaches a reduced value $\Delta_\infty<\Delta_0$, with the strongest depletion occurring near $2\omega_{\mathrm{p}}\simeq2\Delta_0$ (Fig.~\ref{fig:delta-diff_T0_vs_T02}). 
% For $\theta=\pi/4$, this depletion is substantially weaker. 
At $\theta=\pi/4$ and at half-filling, $\delta\zeta^+_{0,\mathbf{k}}\propto A(t)^2(\cos k_x+\cos k_y)$ is proportional to $\zeta_{0,\mathbf{k}}$ and therefore vanishes on the underlying Fermi surface, suppressing the excitation of pairs near the continuum threshold~\cite{PhysRevB.93.180507}.

\subsection{Third Harmonic Generation}\label{sec:THG}
The quadratic coupling to the pump drives both the order-parameter amplitude and the charge density at $2\omega_{\mathrm p}$, and each modulates the current linear in $\mathbf{A}$ to generate a third-harmonic component at $3\omega_{\mathrm p}$. THG is therefore resonantly enhanced at the pair-breaking threshold, $2\omega_{\mathrm p}\simeq2\Delta_0$, which coincides with the Higgs-mode energy $\omega_{\mathrm H}$.

We extract the THG amplitude from the $3\omega_\mathrm{p}$ component of the Fourier transform of $\dot{\mathfrak{J}}_d(t)$, obtained from the full nonlinear time evolution. Figure~\ref{fig:THZ_vs_omegaP_tAM} shows its dependence on the pump frequency $\omega_{\mathrm{p}}$ and the altermagnetic exchange strength $t_{\mathrm{AM}}$ for both models. For axial polarization ($\theta=0$), the resonance occurs slightly below $\omega_{\mathrm{p}}=\Delta_0$, consistent with the pump-induced suppression of the order parameter. For diagonal polarization ($\theta=\pi/4$), the weaker condensate depletion leaves the resonance close to $\omega_{\mathrm p}=\Delta_0$.

\begin{figure}[t]
    \centering
    \includegraphics[width=\linewidth]{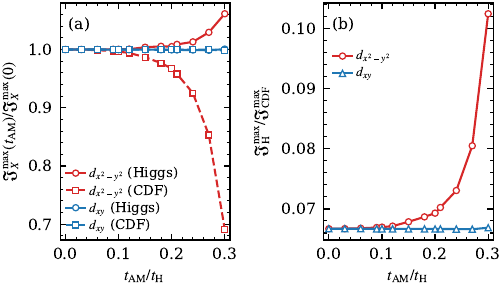}
    \caption{\textbf{Higgs and CDF contributions to the analytical THG current:} Maximum contributions $\mathfrak{J}^{\max}_{X}$ (Higgs: circles, CDF: squares) to the spin-independent third-harmonic current along $\hat{\mathbf u}$ are shown in (a), normalized to $t_{\mathrm{AM}}=0$ for the $d_{x^2-y^2}$ (red) and $d_{xy}$ (blue) models over the range $0.75\Delta_0\leq\omega_{\mathrm{p}}\leq1.25\Delta_0$. For the $d_{x^2-y^2}$ model, the CDF contribution decreases and the Higgs contribution increases with $t_{\mathrm{AM}}$, so the ratio $\mathfrak{J}^{\max}_{\mathrm{H}}/\mathfrak{J}^{\max}_{\mathrm{CDF}}$ in (b) grows while CDF remains dominant. Parameters: $T=0.2$, $V=-4$, $\mu=0$, $A_{0,\mathrm{p}}=0.5$, and $\theta=0$.}
    \label{fig:higgs_cdf_separated}
\end{figure}

Although both models exhibit a resonance near $\omega_{\mathrm{p}}\simeq\Delta_0$, their dependence on the altermagnetic exchange strength differs markedly. For axial polarization, the resonant THG amplitude decreases with increasing $t_{\mathrm{AM}}$ in the $d_{x^2-y^2}$ model, whereas it remains nearly unchanged in the $d_{xy}$ model.
The decrease is small up to $t_{\mathrm{AM}}=0.2$, where the peak amplitudes for the two symmetries remain nearly equal, but becomes large at $t_{\mathrm{AM}}=0.3$.
This large drop coincides with the thermal reduction of $\Delta_0$ in the $d_{x^2-y^2}$ model at $T=0.2$, from $1.38$ to $1.21$, which brings the system close to forming Bogoliubov Fermi surfaces (Sec.~\ref{sec:phase}). The reduced $\Delta_0$ also shifts the resonance to lower $\omega_{\mathrm{p}}$, while $\Delta_0$ in the $d_{xy}$ model stays at $1.38$. These results indicate that the contrasting THG responses are closely related to the different thermal suppression of superconductivity in the two models.

To understand the origin of this symmetry dependence, we evaluate the analytical current of Eq.~\eqref{eq:current-fluctuatioon}, with $\delta\Delta'$ from Eq.~\eqref{eq:delta-fluctuation}, on a $1000\times1000$ momentum grid. We introduce a phenomenological damping $\gamma=0.01\Delta_0$ in the response at $2\omega_{\mathrm p}$. The spin-independent contribution to Eq.~\eqref{eq:current-fluctuatioon} contains two distinct THG channels. The term proportional to $\delta\zeta_{0,\mathbf k}^{+}$ describes the charge-density fluctuation (CDF) contribution associated with the density response $\delta\langle\hat{\Gamma}_0^3\rangle$~\cite{PhysRevB.93.180507}, whereas the term proportional to $\delta\Delta'$ describes the Higgs contribution.
Figure~\ref{fig:higgs_cdf_separated} separates the analytical response for $\theta=0$ into its CDF and Higgs contributions. Although the numerical pump amplitude $A_{0,\mathrm p}=0.5$ produces appreciable nonlinear corrections, including a shift of the resonance, the analytical third-order response, dominated by its CDF contribution, reproduces the principal dependence on $t_{\mathrm{AM}}$ observed in Fig.~\ref{fig:THZ_vs_omegaP_tAM}. Both contributions exhibit a stronger dependence on $t_{\mathrm{AM}}$ in the $d_{x^2-y^2}$ model than in the $d_{xy}$ model. In particular, increasing $t_{\mathrm{AM}}$ suppresses the CDF contribution while slightly enhancing the Higgs contribution in the $d_{x^2-y^2}$ model. Consequently, the ratio of the Higgs to CDF amplitudes increases [Fig.~\ref{fig:higgs_cdf_separated}(b)].

Despite this relative enhancement, the CDF contribution dominates the THG current for the parameters considered, and the Higgs contribution constitutes only a small fraction of the total response~\cite{PhysRevB.93.180507}. Nevertheless, both channels exhibit the same resonance condition $2\omega_{\mathrm p}\simeq2\Delta_0$, so a resonant THG signal alone does not establish the dominance of the Higgs mode. The Higgs mode manifests itself primarily through the resonant dynamics of the superconducting order parameter, such as the depletion in Fig.~\ref{fig:delta-diff_T0_vs_T02}, rather than through the magnitude of the emitted THG current. This behavior is characteristic of the present clean-limit mean-field treatment. Additional effects, such as retardation~\cite{PhysRevB.96.020505}, impurity scattering~\cite{PhysRevB.103.014512}, and quantum geometry~\cite{PhysRevB.114.074508}, can substantially enhance the Higgs contribution.

We restrict the comparison to $t_{\mathrm{AM}}\le0.3$, since superconductivity in the $d_{x^2-y^2}$ model is suppressed slightly above $t_{\mathrm{AM}}=0.3$ for $V=-4$ (Sec.~\ref{sec:phase}). Although the $d_{xy}$ model supports superconductivity at considerably larger exchange fields [Fig.~\ref{fig:phase_tricontour_plot}(b)], the spin-dependent contribution in the first term of Eq.~\eqref{eq:current-fluctuatioon} becomes increasingly important in this regime. The analytical decomposition in Fig.~\ref{fig:higgs_cdf_separated}, which retains only the spin-independent contribution, is therefore restricted to the exchange field range considered here.

\section{Summary and Conclusions}\label{sec:conclusion}
We have investigated how altermagnetic symmetry influences superconducting stability and nonequilibrium optical response. Our results show that superconducting robustness depends not simply on the exchange field strength but on its momentum-space structure relative to the pairing-active states. At half-filling, the $d_{x^2-y^2}$ exchange field is maximal in magnitude at the van Hove points, strongly suppressing the dominant pairing contributions from these regions, whereas the $d_{xy}$ exchange field vanishes there. Consequently, the $d_{x^2-y^2}$ model exhibits a strong finite-temperature suppression of $\Delta_0$ and of the mean-field transition temperature, followed by a discontinuous transition to the normal state, while superconductivity in the $d_{xy}$ model remains robust over a substantially wider exchange field range. At zero temperature, $\Delta_0$ remains nearly unchanged as long as the exchange field blocks no momentum states. These contrasting pairing landscapes are reflected in the driven condensate dynamics and THG response. We also show that the different polarization dependences of the normal-state nonlinear response arise from the separability of the nearest-neighbor dispersions, rather than from symmetry-imposed selection rules. Thus, the momentum-space structure of altermagnetic order plays a central role in shaping both the equilibrium and nonequilibrium properties of altermagnetic superconductors.

The predicted symmetry-dependent optical responses can be probed through complementary THz spectroscopic measurements. THz THG spectroscopy measures the emitted third-harmonic intensity, proportional to $|\widetilde{\dot{\mathfrak{J}}}_{d}(3\omega_{\mathrm p})|^2$, as a function of pump frequency, temperature, and polarization. Polarization-resolved THG measurements have been used to distinguish Higgs and CDF contributions in $s$-wave superconductors~\cite{PhysRevB.96.020505} and to identify symmetry components of the nonlinear response in a $d$-wave superconductor~\cite{PhysRevLett.120.117001}. For axial polarization at finite temperature, our results predict a suppression of resonant THG with increasing exchange strength in the $d_{x^2-y^2}$ model, accompanied by a reduction of $\Delta_0$, while the response of the $d_{xy}$ model remains nearly unchanged. Measuring the THG intensity alongside $\Delta_0(T)$, for example through linear THz conductivity, would test this prediction. The analytical spin-independent response is dominated by the CDF contribution, while the smaller Higgs-amplitude contribution shares the same resonance, although its relative weight increases with exchange strength in the $d_{x^2-y^2}$ model at finite temperature. Separating these contributions therefore requires polarization-dependent measurements or complementary probes of condensate dynamics~\cite{PhysRevB.93.180507,PhysRevB.96.020505}. Pump-induced condensate depletion can also be tracked through THz pump--probe measurements of the transient optical conductivity~\cite{PhysRevLett.109.187002}. In the coherent regime, the gap in the probe spectra after the pump reflects the time-averaged order parameter~\cite{PhysRevB.76.224522}, while its subsequent suppression and Higgs oscillations are reflected in the transient conductivity~\cite{PhysRevB.100.174515}. Such oscillations have been observed in Nb$_{1-x}$Ti$_x$N~\cite{PhysRevLett.111.057002}. We predict that $\Delta_\infty$ is most strongly suppressed near $2\omega_{\mathrm p}\simeq 2\Delta_0$, with weaker depletion for diagonal polarization ($\theta=\pi/4$). While the two models yield similar depletion at $T=0$, at finite temperature $\Delta_\infty$ is lower in the $d_{x^2-y^2}$ model, following the reduction of $\Delta_0$. For superconductors with gaps of a few meV, the required pump frequencies $\omega_{\mathrm p}\simeq\Delta_0$ lie in the THz range.

An important direction for future work is to extend the present framework to sublattice-resolved models of altermagnetism and to unconventional pairing states, such as the $d_{x^2-y^2}$-wave and extended $s$-wave states allowed by spin--sublattice locking~\cite{zylh-rqxl}, where the interplay between the superconducting and altermagnetic symmetries may give rise to additional collective responses. Incorporating spin--orbit coupling, multiband electronic structures, and competing electronic orders will be essential for connecting these predictions to realistic materials. Furthermore, long-range Coulomb interactions~\cite{PhysRev.112.1900,PhysRev.130.439} and impurity scattering can modify the collective-mode response, with disorder potentially enhancing the Higgs contribution to THG~\cite{PhysRevB.103.014512}, while interband quantum-geometric effects can provide additional contributions to the nonlinear optical response~\cite{PhysRevB.114.074508}. More broadly, these developments may establish nonlinear THz spectroscopy as a powerful probe of how magnetic symmetry and momentum-space electronic structure shape the collective properties of superconducting quantum matter.

\begin{acknowledgments}
D.D. acknowledges financial support from the Indian Institute of Technology Gandhinagar (IITGN) through an institute postdoctoral fellowship (Project No.~IP/52014). We acknowledge the National Supercomputing Mission (NSM) for providing computing resources of ``PARAM Ananta'' at IITGN, which is implemented by C-DAC and supported by the Ministry of Electronics and Information Technology (MeitY) and the Department of Science and Technology (DST), Government of India. We also acknowledge the High Performance Computing (HPC) cluster of IITGN, on which part of the numerical calculations were carried out. A.S. acknowledges support from ANRF, DST, India
(File No. ANRF/ECRG/2024/003287/PMS and ANRF/ARG/2025/005337/PS).
\end{acknowledgments}

\section*{Data Availability}
The data that support the findings of this article are openly available~\cite{DuttaZenodo2026}. The simulation code is available from the authors upon reasonable request.

%\section*{AI Use Disclosure}
%The authors used Gemini 4, GPT-6.2/6.3 Astra, and Claude Opus 5.5 for language editing, beautifying figures from the authors' codes, and organizing the data record of Ref.~\cite{DuttaZenodo2026}. The authors checked all outputs and take full responsibility for the content of this article.

\appendix

\section{Block-diagonal decomposition and the equilibrium state}\label{app:equil}
In this Appendix, we show that, for spin-singlet pairing, the equations of motion close on a subset of eight of the sixteen generators $\hat{\Gamma}_j^i$ and reduce to two pseudospin equations, as discussed in Sec.~\ref{sec:eom}. We then derive the self-consistent gap equation used in Sec.~\ref{sec:phase} to determine the equilibrium superconducting state.

Using Eq.~\eqref{eq:linearization}, we express the time-dependent BdG Hamiltonian introduced in Sec.~\ref{sec:eom} in the basis of generators $\hat{\Gamma}_j^i$ as
\begin{align}
    \hat{\mathcal{H}}_{\mathrm{BdG},\mathbf{k}}(t)={}&\tfrac12\Bigl[\delta\zeta^-_{0,\mathbf{k}}\hat{\Gamma}^0_0+\bigl(2\zeta_{0,\mathbf{k}}+\delta\zeta^+_{0,\mathbf{k}}\bigr)\hat{\Gamma}^3_0\nonumber\\
    &+\delta\zeta^-_{s,\mathbf{k}}\hat{\Gamma}^0_3+\bigl(2\zeta_{s,\mathbf{k}}+\delta\zeta^+_{s,\mathbf{k}}\bigr)\hat{\Gamma}^3_3\Bigr]\nonumber\\
    &-\Delta'(t)\,\hat{\Gamma}^2_2-\Delta''(t)\,\hat{\Gamma}^1_2\,.
    \label{eq:A-HGamma}
\end{align}
In the reordered basis $(c_{\mathbf{k}\uparrow},c^{\dagger}_{-\mathbf{k}\downarrow},c_{\mathbf{k}\downarrow},-c^{\dagger}_{-\mathbf{k}\uparrow})$, the generators in Eq.~\eqref{eq:A-HGamma}, together with $\hat{\Gamma}^1_1$ and $\hat{\Gamma}^2_1$, are block diagonal, $\hat{\Gamma}^i_j=\mathrm{diag}(\hat{M}_{\uparrow},\hat{M}_{\downarrow})$, with
\begin{align}
    \hat{\Gamma}^0_0&\to(\hat{1},\hat{1}), & \hat{\Gamma}^3_3&\to(\hat{1},-\hat{1}),\nonumber\\
    \hat{\Gamma}^3_0&\to(\hat{\tau}^3,\hat{\tau}^3), & \hat{\Gamma}^0_3&\to(\hat{\tau}^3,-\hat{\tau}^3),\nonumber\\
    \hat{\Gamma}^2_2&\to(-\hat{\tau}^1,-\hat{\tau}^1), & \hat{\Gamma}^1_1&\to(\hat{\tau}^1,-\hat{\tau}^1),\nonumber\\
    \hat{\Gamma}^1_2&\to(\hat{\tau}^2,\hat{\tau}^2), & \hat{\Gamma}^2_1&\to(\hat{\tau}^2,-\hat{\tau}^2),
    \label{eq:A-dict}
\end{align}
where $\hat{M}_{\uparrow}$ acts within the pair ${(\mathbf{k}\uparrow,-\mathbf{k}\downarrow)}$ and $\hat{M}_{\downarrow}$ within ${(\mathbf{k}\downarrow,-\mathbf{k}\uparrow)}$, and $\hat{\tau}^a$ ($a=1,2,3$) are the Pauli matrices in the particle--hole space of a pair. The remaining eight generators describe spin-flip and equal-spin pairing processes and connect the two pairs. Since neither $\hat{\mathcal{H}}_{\mathrm{BdG},\mathbf{k}}$ nor $\hat{\rho}_{\mathbf{k}}(0)$ contains them, their expectation values vanish at all times, and Eq.~\eqref{eq:lvne} splits into two $2\times2$ problems. The block of the pair $(\mathbf{k}\sigma,-\mathbf{k}\bar{\sigma})$, where $\bar{\sigma}$ denotes the spin opposite to $\sigma$, is
\begin{align}
    \hat{\mathcal{H}}_{\mathbf{k}\sigma}(t)&=\begin{pmatrix}\zeta_{\sigma,\mathbf{k}-e\mathbf{A}} & \Delta(t)\\ \Delta^{*}(t) & -\zeta_{\bar{\sigma},-\mathbf{k}-e\mathbf{A}}\end{pmatrix}\nonumber\\
    &=\varepsilon_{\mathbf{k}\sigma}(t)\,\hat{1}+\mathbf{b}_{\mathbf{k}\sigma}(t)\cdot\hat{\boldsymbol{\tau}}\,,\nonumber\\
    \mathbf{b}_{\mathbf{k}\sigma}(t)&=\bigl(\Delta',\,-\Delta'',\,\tfrac12\Sigma_{\mathbf{k}\sigma}\bigr)\,,
    \label{eq:A-block}
\end{align}
with $\hat{\boldsymbol{\tau}}=(\hat{\tau}^1,\hat{\tau}^2,\hat{\tau}^3)$, $\varepsilon_{\mathbf{k}\sigma}=\frac12\delta\zeta^-_{0,\mathbf{k}}+\sigma_s(\zeta_{s,\mathbf{k}}+\frac12\delta\zeta^+_{s,\mathbf{k}})$, and the pair energy $\Sigma_{\mathbf{k}\sigma}=2\zeta_{0,\mathbf{k}}+\delta\zeta^+_{0,\mathbf{k}}+\sigma_s\,\delta\zeta^-_{s,\mathbf{k}}$, where $\Sigma_{\mathbf{k}\uparrow}$ is $\Sigma_{\mathbf{k}}$ of Eq.~\eqref{eq:pair-energy}. The pairing field and the pair energy act on the pair as an effective magnetic field $\mathbf{b}_{\mathbf{k}\sigma}$ on a pseudospin~\cite{PhysRev.112.1900,Coleman2015}. Writing $\hat{\rho}_{\mathbf{k}\sigma}=\frac12 \nu_{\mathbf{k}\sigma}\hat{1}+\mathbf{m}_{\mathbf{k}\sigma}\cdot\hat{\boldsymbol{\tau}}$, Eq.~\eqref{eq:lvne} becomes the Bloch equation
\begin{align}
    \dot{\mathbf{m}}_{\mathbf{k}\sigma}=2\,\mathbf{b}_{\mathbf{k}\sigma}(t)\times\mathbf{m}_{\mathbf{k}\sigma}\,,\qquad \dot{\nu}_{\mathbf{k}\sigma}=0\,.
    \label{eq:A-bloch}
\end{align}
By Eq.~\eqref{eq:A-dict}, the expectation values $\langle\hat{\Gamma}^i_j\rangle_{\mathbf{k}}$ are sums and differences of the two pseudospins,
\begin{align}
    \bigl(-\langle\hat{\Gamma}^2_2\rangle_{\mathbf{k}},\langle\hat{\Gamma}^1_2\rangle_{\mathbf{k}},\langle\hat{\Gamma}^3_0\rangle_{\mathbf{k}}\bigr)&=\sum_{\sigma}\mathbf{m}_{\mathbf{k}\sigma}\,,\nonumber\\
    \bigl(\langle\hat{\Gamma}^1_1\rangle_{\mathbf{k}},\langle\hat{\Gamma}^2_1\rangle_{\mathbf{k}},\langle\hat{\Gamma}^0_3\rangle_{\mathbf{k}}\bigr)&=\sum_{\sigma}\sigma_s\,\mathbf{m}_{\mathbf{k}\sigma}\,,
    \label{eq:A-Gm}
\end{align}
and $\langle\hat{\Gamma}^0_0\rangle_{\mathbf{k}}=\frac12\sum_\sigma \nu_{\mathbf{k}\sigma}$, $\langle\hat{\Gamma}^3_3\rangle_{\mathbf{k}}=\frac12\sum_\sigma\sigma_s \nu_{\mathbf{k}\sigma}$. The sums describe the singlet pair amplitude ($\hat{\Gamma}^2_2$, $\hat{\Gamma}^1_2$) and the charge density ($\hat{\Gamma}^3_0$). The differences describe the $S_z=0$ triplet pair amplitude ($\hat{\Gamma}^1_1$, $\hat{\Gamma}^2_1$) and the $\mathbf{k}$-odd part of the spin polarization ($\hat{\Gamma}^0_3$).

In equilibrium, $\Delta=\Delta_0$ is real, and the levels of $\hat{\mathcal{H}}_{\mathbf{k}\sigma}$ are $\sigma_s\zeta_{s,\mathbf{k}}\pm E_{\mathbf{k}}$, so the exchange field shifts both levels of a pair rigidly, similar to a Zeeman field. The thermal state $\hat{\rho}_{\mathbf{k}\sigma}=f_D(\hat{\mathcal{H}}_{\mathbf{k}\sigma})$, with $f_D(E)=(e^{\beta E}+1)^{-1}$, therefore has
\begin{align}
    \mathbf{m}^{0}_{\mathbf{k}\sigma}=-\frac{x_{\mathbf{k}}}{2E_{\mathbf{k}}}\,\mathbf{b}^{0}_{\mathbf{k}}\,,\qquad \mathbf{b}^{0}_{\mathbf{k}}=\bigl(\Delta_0,0,\zeta_{0,\mathbf{k}}\bigr)\,,
    \label{eq:A-rho0}
\end{align}
for both pairs, where $x_{\mathbf{k}}=f_D(\sigma_s\zeta_{s,\mathbf{k}}-E_{\mathbf{k}})-f_D(\sigma_s\zeta_{s,\mathbf{k}}+E_{\mathbf{k}})$ is the thermal factor of Eq.~\eqref{eq:xk}. By Eq.~\eqref{eq:A-Gm}, the equilibrium state has $\langle\hat{\Gamma}^3_0\rangle_{\mathbf{k}}=-x_{\mathbf{k}}\zeta_{0,\mathbf{k}}/E_{\mathbf{k}}$ and $\langle\hat{\Gamma}^2_2\rangle_{\mathbf{k}}=x_{\mathbf{k}}\Delta_0/E_{\mathbf{k}}$, while $\langle\hat{\Gamma}^1_2\rangle_{\mathbf{k}}$, $\langle\hat{\Gamma}^1_1\rangle_{\mathbf{k}}$, $\langle\hat{\Gamma}^2_1\rangle_{\mathbf{k}}$, and $\langle\hat{\Gamma}^0_3\rangle_{\mathbf{k}}$ vanish. The pair amplitude is $\langle c_{-\mathbf{k}\downarrow}c_{\mathbf{k}\uparrow}\rangle=m^1_{\mathbf{k}\uparrow}-im^2_{\mathbf{k}\uparrow}=-x_{\mathbf{k}}\Delta_0/(2E_{\mathbf{k}})$, and inserting it into the definition of $\Delta$ in Sec.~\ref{sec:model} gives the gap equation, Eq.~\eqref{eq:sce}.

\section{Linear response and the current}\label{app:LR}
In this Appendix, we derive the expressions for the dynamical current [Eq.~\eqref{eq:current-fluctuatioon}] and the amplitude fluctuation [Eq.~\eqref{eq:delta-fluctuation}] entering the current response, as discussed in Sec.~\ref{sec:optical}, starting from the Bloch equation~\eqref{eq:A-bloch}.

We first consider the normal state, where $\Delta_0=\delta\Delta=0$. In this case, both $\mathbf{b}_{\mathbf{k}\sigma}(t)$ and $\mathbf{m}^0_{\mathbf{k}\sigma}$ remain aligned along the 3-axis at all times. Equation~\eqref{eq:A-bloch} then yields $\dot{\mathbf{m}}_{\mathbf{k}\sigma}=0$, implying that the density matrix retains its equilibrium value to all orders in $\mathbf{A}$. Consequently, $\delta\langle\hat{\Gamma}_j^i\rangle_{\mathbf{k}}=0$, and only $\boldsymbol{\mathfrak{J}}_0$ contributes to the current.

In the superconducting state, we write $\mathbf{b}_{\mathbf{k}\sigma}=\mathbf{b}^0_{\mathbf{k}}+\delta\mathbf{b}_{\mathbf{k}\sigma}$ and $\mathbf{m}_{\mathbf{k}\sigma}=\mathbf{m}^0_{\mathbf{k}\sigma}+\delta\mathbf{m}_{\mathbf{k}\sigma}$, with $\delta\mathbf{b}_{\mathbf{k}\sigma}=(\delta\Delta',-\delta\Delta'',\frac12\delta\Sigma_{\mathbf{k}\sigma})$ and $\delta\Sigma_{\mathbf{k}\sigma}=\delta\zeta^+_{0,\mathbf{k}}+\sigma_s\,\delta\zeta^-_{s,\mathbf{k}}$. To first order in $\delta\mathbf{b}_{\mathbf{k}\sigma}$, Eq.~\eqref{eq:A-bloch} gives $\delta\dot{\mathbf{m}}_{\mathbf{k}\sigma}=2(\mathbf{b}^0_{\mathbf{k}}\times\delta\mathbf{m}_{\mathbf{k}\sigma}+\delta\mathbf{b}_{\mathbf{k}\sigma}\times\mathbf{m}^0_{\mathbf{k}\sigma})$. We solve it in frequency space~\cite{PhysRevB.101.184519}, with $\delta X(t)=\int d\omega\,\delta X(\omega)e^{i\omega t}$ for every deviation, and obtain
\begin{align}
    \delta\mathbf{m}_{\mathbf{k}\sigma}(\omega)=\frac{x_{\mathbf{k}}}{E_{\mathbf{k}}}\,\frac{i\omega\,\mathbf{b}^0_{\mathbf{k}}\times\delta\mathbf{b}_{\mathbf{k}\sigma}+2\,\mathbf{b}^0_{\mathbf{k}}\times\bigl(\mathbf{b}^0_{\mathbf{k}}\times\delta\mathbf{b}_{\mathbf{k}\sigma}\bigr)}{4E^2_{\mathbf{k}}-\omega^2}\,.
    \label{eq:B-dm}
\end{align}
The pole at $\omega=2E_{\mathbf{k}}$ belongs to the two-quasiparticle continuum. The two components used below are
\begin{align}
    \delta m^1_{\mathbf{k}\sigma}&=-\frac{x_{\mathbf{k}}\zeta_{0,\mathbf{k}}}{E_{\mathbf{k}}}\,\frac{X_{\mathbf{k}\sigma}}{4E^2_{\mathbf{k}}-\omega^2}\,,\nonumber\\
    \delta m^3_{\mathbf{k}\sigma}&=\frac{x_{\mathbf{k}}\Delta_0}{E_{\mathbf{k}}}\,\frac{X_{\mathbf{k}\sigma}}{4E^2_{\mathbf{k}}-\omega^2}\,,
    \label{eq:B-dm13}
\end{align}
with $X_{\mathbf{k}\sigma}=2\zeta_{0,\mathbf{k}}\delta\Delta'-i\omega\,\delta\Delta''-\Delta_0\,\delta\Sigma_{\mathbf{k}\sigma}$.

\textit{Amplitude fluctuation.} The definition of $\Delta$ in Sec.~\ref{sec:model} gives $\delta\Delta'=(V/\mathcal{V})\sum_{\mathbf{k}}\delta m^1_{\mathbf{k}\uparrow}$. For $\delta\Delta''=0$, Eq.~\eqref{eq:B-dm13} turns this condition into Eq.~\eqref{eq:delta-fluctuation}.

\textit{Current.} For on-site pairing, only the dispersions in Eq.~\eqref{eq:A-HGamma} depend on $\mathbf{A}$. The velocity vertex of Eq.~\eqref{eq:total_current} therefore contains $\hat{\Gamma}^3_0$ and $\hat{\Gamma}^0_3$ with the coefficients $\frac12\delta\mathbf{v}^-_{0,\mathbf{k}}$ and $\frac12(2\mathbf{v}_{s,\mathbf{k}}+\delta\mathbf{v}^+_{s,\mathbf{k}})$, and $\hat{\Gamma}^0_0$ and $\hat{\Gamma}^3_3$, whose expectation values are constant because $\dot{\nu}_{\mathbf{k}\sigma}=0$ and which contribute only to $\boldsymbol{\mathfrak{J}}_0$. The dynamical current is thus
\begin{align}
    \delta\boldsymbol{\mathfrak{J}}={}&\frac{e}{2\mathcal{V}}\sum_{\mathbf{k}}\Bigl[\delta\mathbf{v}^-_{0,\mathbf{k}}\,\delta\langle\hat{\Gamma}^3_0\rangle_{\mathbf{k}}+\bigl(2\mathbf{v}_{s,\mathbf{k}}+\delta\mathbf{v}^+_{s,\mathbf{k}}\bigr)\,\delta\langle\hat{\Gamma}^0_3\rangle_{\mathbf{k}}\Bigr]\,,
    \label{eq:B-dJ}
\end{align}
where products of time-dependent factors become convolutions in frequency space. By Eqs.~\eqref{eq:A-Gm} and \eqref{eq:B-dm13},
\begin{align}
    \delta\langle\hat{\Gamma}^3_0\rangle_{\mathbf{k}}&=\frac{2x_{\mathbf{k}}\Delta_0}{E_{\mathbf{k}}}\,\frac{2\zeta_{0,\mathbf{k}}\delta\Delta'-i\omega\,\delta\Delta''-\Delta_0\,\delta\zeta^+_{0,\mathbf{k}}}{4E^2_{\mathbf{k}}-\omega^2}\,,\nonumber\\
    \delta\langle\hat{\Gamma}^0_3\rangle_{\mathbf{k}}&=-\frac{2x_{\mathbf{k}}\Delta_0^2}{E_{\mathbf{k}}}\,\frac{\delta\zeta^-_{s,\mathbf{k}}}{4E^2_{\mathbf{k}}-\omega^2}\,.
    \label{eq:B-dG}
\end{align}
Inserting Eq.~\eqref{eq:B-dG} into Eq.~\eqref{eq:B-dJ} gives Eq.~\eqref{eq:current-fluctuatioon}. The spin polarization $\delta\langle\hat{\Gamma}^0_3\rangle_{\mathbf{k}}$ yields $\boldsymbol{\mathcal{K}}_{s,\mathbf{k}}$, which requires $\zeta_{s,\mathbf{k}}\neq0$. The charge density $\delta\langle\hat{\Gamma}^3_0\rangle_{\mathbf{k}}$ yields $\boldsymbol{\mathcal{K}}_{0,\mathbf{k}}$, which contains the CDF contribution, driven by $\delta\zeta^+_{0,\mathbf{k}}$, and the Higgs contribution, driven by $\delta\Delta'$.

\bibliography{references}

\end{document}